%% file: main.tex
\RequirePackage{fix-cm}
\documentclass[aps,prl,reprint,amsmath,amssymb,longbibliography,nobibnotes]{revtex4-2}
\usepackage{graphicx}
\usepackage{microtype}
\usepackage{tikz}
\usetikzlibrary{arrows.meta}
\definecolor{ink}{HTML}{17354C}
\definecolor{tealx}{HTML}{006B68}
\definecolor{rust}{HTML}{AD4024}
\definecolor{framegray}{HTML}{AEC1CC}
\usepackage[colorlinks=true,linkcolor=tealx,citecolor=tealx,urlcolor=tealx]{hyperref}
\hypersetup{pdftitle={Error Suppression by Frequency Separation in Perturbative Quantum Simulation},
  pdfauthor={Kaiyi Guo and Qi Zhao},
  pdfsubject={Penalty Hamiltonians and single-pulse preparation for perturbative quantum simulation}}
\newcommand{\ket}[1]{\lvert #1\rangle}
\newcommand{\bra}[1]{\langle #1\rvert}
\newcommand{\norm}[1]{\lVert #1\rVert}
\newcommand{\ii}{\mathrm{i}}
\newcommand{\tr}{\operatorname{tr}}
\newcommand{\Ht}{H_{\mathrm{tar}}}
\newcommand{\Hp}{H_{\mathrm{p}}}
\newcommand{\Wp}{W_{\lambda}}
\newcommand{\Up}{U_{\mathrm{p}}}
\newcommand{\ep}{\varepsilon}
\newcommand{\err}{\mathcal E}
\newcommand{\topic}[1]{\par\emph{#1.---}\ignorespaces}
\newtheorem{theorem}{Theorem}
\newcounter{hypothesis}[theorem]
\renewcommand{\thehypothesis}{\roman{hypothesis}}
\newcommand{\hypothesis}[2]{\par\noindent\refstepcounter{hypothesis}\label{hyp:#1}\makebox[2.05em][l]{\hyperref[verify:#1]{(\thehypothesis)}}\emph{#2.}\enspace\ignorespaces}
\newcommand{\checkhyp}[2]{\par\smallskip\phantomsection\label{verify:#1}\noindent\textbf{(\ref{hyp:#1}) #2.}\enspace\ignorespaces}
\begin{document}

\title{Error Suppression by Frequency Separation in Perturbative Quantum Simulation}
\author{Kaiyi Guo}
\author{Qi Zhao}
\email{zhaoqi@cs.hku.hk}
\affiliation{QICI Quantum Information and Computation Initiative, School of Computing and Data Science,\\
The University of Hong Kong, Pokfulam Road, Hong Kong SAR, China}

\begin{abstract}
We show how a penalty Hamiltonian of strength $\lambda$ can protect interactions generated at second order in perturbation theory. We first match the effective Hamiltonian to the target and exclude transitions to unused states at the same penalty energy. For detectable static errors, we then choose odd coupling harmonics distinct from the frequencies of errors and direct interactions. One pulse prepares the virtual amplitudes. At fixed system size, we improve the worst-case infidelity bound from $O(\lambda^{-1})$ to $O(\lambda^{-2})$ uniformly over any fixed time interval. Building on the four-qubit encoding of Cao \emph{et al.}, we alternate two-body penalties to eliminate a resonance with single-qubit errors. The same pattern supports open Ising chains with arbitrary real couplings and transverse fields. Simulations on 8, 12, and 16 qubits show inverse-square scaling. On eight qubits at $\lambda=3200$, accounting for logical evolution during preparation and readout reduces mean infidelity 38-fold relative to the uncorrected pulse pair.
\end{abstract}
\maketitle
\setlength{\abovedisplayskip}{5pt plus 2pt minus 2pt}
\setlength{\belowdisplayskip}{5pt plus 2pt minus 2pt}
\setlength{\belowdisplayshortskip}{4pt plus 2pt minus 1pt}
\setlength{\dbltextfloatsep}{10pt plus 2pt minus 2pt}
\setlength{\textfloatsep}{11pt plus 2pt minus 2pt}
\setlength{\jot}{2pt}
\setlength{\floatsep}{9pt plus 2pt minus 2pt}
\setlength{\dblfloatsep}{9pt plus 2pt minus 2pt}

\topic{Introduction}
An analog quantum simulator reproduces the dynamics of a target system by tuning a device Hamiltonian~\cite{feynman,review}. Zhang \emph{et al.} used 53 trapped ions to observe a dynamical phase transition in a long-range transverse-field Ising model~\cite{zhang}. Local observables can be stable under weak perturbations~\cite{trivedi}. Accurate local measurements alone do not guarantee high state fidelity. For example, the orthogonal Bell states $(\ket{00}\pm\ket{11})/\sqrt{2}$ give identical averages for every single-spin observable. How can we protect the full state against unknown static fields?

A penalty Hamiltonian can assign one energy to the code and different energies to states reached by errors~\cite{jfs,bfz}. Increasing the penalty strength $\lambda$ then makes contributions from different transition times oscillate rapidly and largely cancel. In lattice gauge theories, spatially varying penalties can prevent resonances between gauge violations at different sites~\cite{gauge}.

Restricting the device to two-body interactions poses two challenges. First, commuting two-body penalties cannot protect a degenerate ground space against arbitrary single-qubit errors~\cite{nogo}. Subsystem codes allow noncommuting penalties~\cite{jr,ml,sing}. Cao \emph{et al.}~\cite{cao} retained commuting terms by encoding two spins per four-qubit block in an excited eigenspace.

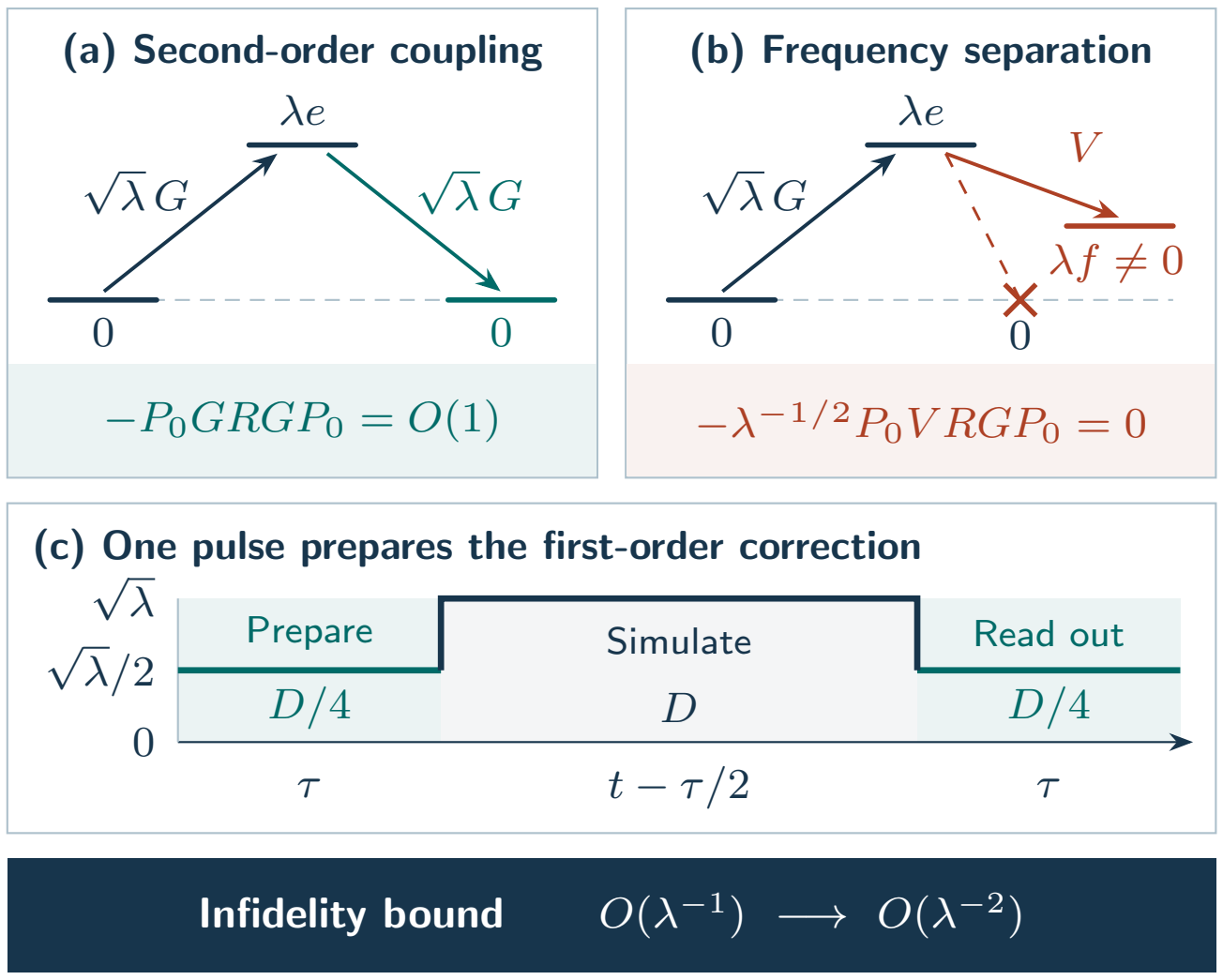
\begin{figure}[t]
\centering
\resizebox{\columnwidth}{!}{\input{mechanism.tex}}
\caption{\label{fig:mechanism}Protecting a second-order interaction.
(a) Two factors of $\sqrt{\lambda}$ cancel the $\lambda$ in the energy denominator. $R$ supplies the remaining $1/e$ [Eq.~\eqref{eq:inverse}].
(b) Frequency separation blocks the return via $V$ (dashed), eliminating the mixed term in Eq.~\eqref{eq:cross}.
(c) One pulse prepares the virtual amplitude [Eq.~\eqref{eq:dressed}]. A second cancels it to first order for readout. Height gives the coefficient of $G$. The bound holds at fixed size and time.}
\end{figure}

Second, an Ising bond between blocks then acts on four qubits. Two-body couplings can generate it at second order~\cite{cao,ot,bdlt}. One changes the penalty energy and the other restores it [Fig.~\ref{fig:mechanism}(a)]. Cao \emph{et al.} varied block energies to avoid interference between bonds. A stray field can still reverse a coupling's energy change and alter the simulated dynamics [Eq.~(B17b) of Ref.~\cite{cao}]. At fixed size and time, the infidelity bounds in Ref.~\cite{cao} scale as $O(\lambda^{-2})$ for direct interactions [Eq.~(5)] and $O(\lambda^{-1})$ for virtual ones [Theorem III.1].

We recover the inverse-square bound for virtual interactions. Separating coupling and error frequencies blocks the unwanted return. Choosing odd harmonics lets one pulse prepare all first-order virtual amplitudes.

\topic{Frequency separation}
An encoding $W$ with $W^\dagger W=I$ maps $\ket{\psi}$ to $W\ket{\psi}$. For every input, the device Hamiltonian $H_\lambda$ should reproduce the target $\Ht$,
\[
 e^{-\ii H_\lambda t}W\ket{\psi}\simeq We^{-\ii\Ht t}\ket{\psi}.
\]
The squared state error bounds the infidelity. Write the penalty as $\Hp=\sum_e e\Pi_e$. Our bare encoding satisfies $\Hp W_0=0$. The projector $P_0=\Pi_0$ includes all zero-energy states, even those outside the code.

First consider a static error $V$ acting alongside the penalty $\lambda\Hp$. With $\hbar=1$, the interaction picture gives $V_I(u)=e^{\ii\lambda\Hp u}Ve^{-\ii\lambda\Hp u}$. Projecting from $P_0$ to $\Pi_e$ leaves a single phase. For $e\ne0$ the first-order amplitude is
\begin{equation}
-\ii\int_0^t e^{\ii\lambda eu}\Pi_e V P_0\,du
=\frac{1-e^{\ii\lambda et}}{\lambda e}\Pi_e V P_0 .
\label{eq:static}
\end{equation}
The numerator is bounded by two, giving $O(\lambda^{-2})$ probability at this order. At $e=0$ the amplitude is $-\ii tP_0VP_0$, so we require $P_0VP_0=0$ throughout the zero-energy space.

We add a coupling $G$ to drive virtual transitions and a term $D$ for direct interactions and compensating fields,
\begin{equation}
H_\lambda=\lambda\Hp+\sqrt{\lambda}\,G+D+V,
\qquad P_0GP_0=0 .
\label{eq:device}
\end{equation}
Only $P_0DP_0$ acts within $P_0$ at first order. A virtual return via $\lambda e$ has denominator $-\lambda e$~\cite{sw}. Set
\begin{equation}
 R=\sum_{e\ne0}\frac{\Pi_e}{e},\qquad \Hp R=I-P_0 .
\label{eq:inverse}
\end{equation}
Two couplings give $-P_0GRGP_0$ at fixed strength since $(\sqrt\lambda)^2/\lambda=1$. Including $D$, we require
\begin{equation}
 P_0(D-GRG)W_0=W_0\Ht .
\label{eq:match}
\end{equation}
The code must evolve under $\Ht$ without coupling to unused zero-energy states. Multiplying by $W_0^\dagger$ on the left would miss such leakage.

If $V$ replaces one coupling, only one factor of $\sqrt\lambda$ remains. The two orderings sum to
\begin{equation}
 -\frac{1}{\sqrt{\lambda}}P_0(GRV+VRG)P_0 .
\label{eq:cross}
\end{equation}
At fixed time this can give an $O(\lambda^{-1/2})$ state error and hence $O(\lambda^{-1})$ infidelity. Resolve one ordering as
\begin{equation}
 P_0GRVP_0=\sum_{e\ne0}\frac{P_0G\Pi_e V P_0}{e}.
\label{eq:paths}
\end{equation}
For a term to survive, $V$ must supply the energy change $e$ and $G$ must supply $-e$.

Let $\mathcal F(O)$ collect all $e'-e$ with $\Pi_{e'}O\Pi_e\ne0$. Both signs occur for Hermitian $O$. The physical frequencies are $\lambda(e'-e)$.

Replacing $V$ by $D$ in Eq.~\eqref{eq:cross} also gives order $\lambda^{-1/2}$, as do three couplings with two denominators, $(\sqrt{\lambda})^3/\lambda^2$. To exclude all three processes, choose $\omega>0$ with
\begin{equation}
\begin{aligned}
\mathcal F(G)\cap\bigl[\mathcal F(D)\cup\mathcal F(V)\bigr]&=\varnothing,\\
\mathcal F(G)&\subseteq(2\mathbb Z+1)\omega .
\end{aligned}
\label{eq:frequencies}
\end{equation}
The first line prevents a return using one $G$ and one $V$ or $D$ [Fig.~\ref{fig:mechanism}(b)]. The second permits two opposite changes, but three odd integers cannot sum to zero. Thus, writing $B=D+V$,
\begin{equation}
P_0(GRB+BRG)P_0=P_0GRGRGP_0=0 .
\label{eq:rule}
\end{equation}
Two errors can still return, at order $1/\lambda$.

\topic{State preparation and error bound}
Even at $V=0$, starting from $W_0$ gives $O(\lambda^{-1})$ leakage probability. The coupling $\sqrt\lambda G$ across a gap $\lambda e$ produces an amplitude of order $\ep=\lambda^{-1/2}$. To prepare it in advance, expand
\begin{equation}
H_\lambda(W_0+\ep A_1)=
\sqrt{\lambda}\,(\Hp A_1+GW_0)+O(1).
\end{equation}
Canceling the leading term with $P_0A_1=0$ gives the first-order Schrieffer--Wolff (SW) correction $A_1=-RGW_0$~\cite{sw}. How can one pulse supply all factors $1/e$?

Fast control has been used for protection~\cite{mbl} and ground-state preparation~\cite{bang}. For every logical input we halve $G$ and apply $D/4$ during a single pulse,
\begin{equation}
\begin{aligned}
\Up(V)&=e^{-\ii\tau(\lambda\Hp+\sqrt\lambda G/2+D/4+V)},\\
\tau&=\frac{\pi}{\lambda\omega},\quad \Up=\Up(0),\quad \Wp=\Up W_0 .
\end{aligned}
\label{eq:pulse}
\end{equation}
During the pulse, $D$ and $V$ contribute $O(\ep^2)$. A transition at $u$ leaves time $\tau-u$ at energy $\lambda e$. The first-order coefficient of $\Pi_e GW_0$ is
\begin{equation}
-\frac{\ii\sqrt{\lambda}}{2}\int_0^\tau
e^{-\ii\lambda e(\tau-u)}\,du
=\frac{e^{-\ii\pi e/\omega}-1}{2\sqrt{\lambda}\,e}.
\label{eq:phase}
\end{equation}
Every odd harmonic gives phase $-1$. The numerator $-2$ thus compensates the half-strength drive. Summing gives
\begin{equation}
\Wp=W_0-\lambda^{-1/2}RGW_0+O(\lambda^{-1}).
\label{eq:dressed}
\end{equation}
Two equal changes half a period apart cancel all odd harmonics by input shaping~\cite{zv,mg}. Section S2 treats smooth ramps.

Halving $G$ quarters the virtual interaction. Using $D/4$ keeps both parts of $\Ht$ in step, giving logical time $\tau/4$ per pulse to second order in $\ep$ (End Matter). With a second forward pulse for readout [Fig.~\ref{fig:mechanism}(c)], the main interval is $t-\tau/2$ for $t\ge\tau/2$ and the laboratory time is $t+3\tau/2$.

To include leakage and logical errors, we define the worst-case infidelity by
\begin{equation}
\begin{aligned}
K_W(t)&=e^{\ii\Ht t}W^\dagger e^{-\ii H_\lambda t}W,\\
\err_T(W;V)&=\sup_{\norm{\psi}=1,\,0\le t\le T}
 \bigl(1-|\bra{\psi}K_W(t)\ket{\psi}|^2\bigr).
\end{aligned}
\label{eq:metric}
\end{equation}

\begin{theorem}[Inverse-square infidelity bound]\label{thm:main}
\normalfont\hfill\break
Fix $\Hp,G,D,\Ht,W_0$ in finite dimensions and $\omega>0$. For Eq.~\eqref{eq:device}, suppose the following hold for every allowed static $V$ with $\norm V\le v$.
\hypothesis{code}{Encoding} $W_0^\dagger W_0=I$ and $\Hp W_0=0$.
\hypothesis{detect}{Error detection} $P_0VP_0=0$.
\hypothesis{separate}{Frequency separation} $\mathcal F(G)\cap[\mathcal F(V)\cup\mathcal F(D)]=\varnothing$.
\hypothesis{odd}{Odd harmonics} $\mathcal F(G)\subseteq(2\mathbb Z+1)\omega$.
\hypothesis{match}{Target matching} $P_0(D-GRG)W_0=W_0\Ht$.

Then $\Wp=\Up W_0$ from Eq.~\eqref{eq:pulse} satisfies
\begin{equation}
\sup_V\err_T(\Wp;V)\le\frac{C(1+T)^2}{\lambda^2}
\label{eq:result}
\end{equation}
for $\lambda\ge1$ and $T\ge0$, with $C$ independent of $\lambda,T,V$.
\end{theorem}

\setlength{\dbltextfloatsep}{4pt plus 1pt minus 1pt}
\setlength{\textfloatsep}{6pt plus 1pt minus 1pt}
\begin{figure*}[t]
\centering
\includegraphics[width=.87\textwidth,trim=0 11bp 0 3bp,clip]{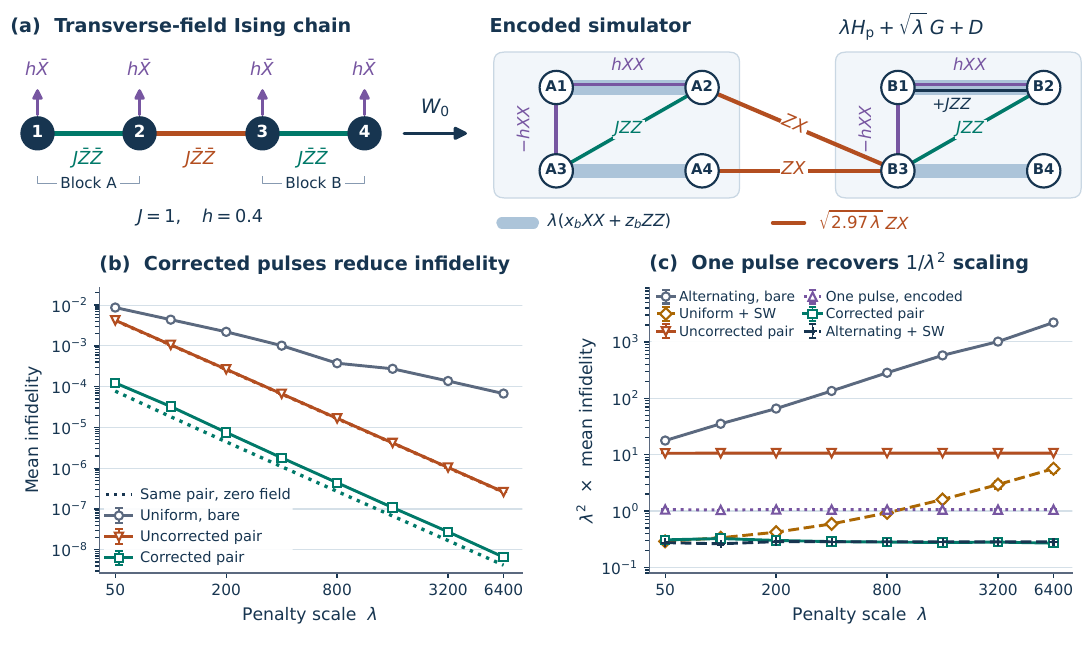}
\caption{\label{fig:scaling}(a) The $ZX$ links generate $\bar Z_2\bar Z_3$ at second order. The $ZZ$ term on B1 and B2 cancels the induced field.
(b,c) \emph{Uniform} uses $(x,z)=(1,3)$ on both blocks. \emph{Alternating} uses the A and B penalties in Eq.~\eqref{eq:alternating}. \emph{Bare} uses $W_0$. \emph{SW} adds the first-order Schrieffer--Wolff rotation.
All pulse protocols use alternating penalties. \emph{One pulse, encoded} uses one ideal pulse ($D$ off) to define both input and target output. A \emph{pair} adds a readout pulse. The \emph{uncorrected pair} omits $D$ during pulses and evolves for $t$ between them. The \emph{corrected pair} uses $D/4$ and $t-\tau/2$.
In (b), \emph{same pair, zero field} sets only the noise $V$ to zero (dotted). Flat curves in (c) indicate $1/\lambda^2$ decay. Bars give 95\% bootstrap intervals over 16 fields.}
\end{figure*}

To prove the bound we choose $A$ so Eqs.~\eqref{eq:match} and \eqref{eq:rule} cancel $P_0(H_\lambda A-A\Ht)$ through order $\ep$. Unitarity gives
\begin{equation}
\begin{aligned}
&\norm{e^{-\ii H_\lambda t}\Wp-\Wp e^{-\ii\Ht t}}\\
&\qquad\le 2\norm{\Wp-A}+t\norm{H_\lambda A-A\Ht}.
\end{aligned}
\label{eq:bound}
\end{equation}
The pulse supplies the first correction independently of $V$. Both norms are $O(\ep^2)$. Squaring proves Eq.~\eqref{eq:result}. The noisy pulse pair gives the same scaling (End Matter).

\newpage
\begingroup
\renewcommand{\arraystretch}{0.96}
\linespread{0.97}\selectfont
\setlength{\abovedisplayskip}{3pt plus 1pt minus 1pt}
\setlength{\belowdisplayskip}{3pt plus 1pt minus 1pt}
\setlength{\belowdisplayshortskip}{3pt plus 1pt minus 1pt}
\setlength{\jot}{1.5pt}
\begin{table}[t]
\caption{\label{tab:ising}Ising simulator $H_\lambda=\lambda\Hp+\sqrt{\lambda}G+D+V$. Sum over sites and blocks. Qubits $1$--$4$ belong to block $b$ unless labeled by $c=b+1$. The mapping holds on the code~\eqref{eq:block} with the phases of Eq.~\eqref{eq:bell}.}
\begin{ruledtabular}
\begin{tabular}{lll}
Term & Contribution & Role\\
\hline
$\Ht$~\eqref{eq:target} & $J_k\bar Z_k\bar Z_{k+1},\ h_k\bar X_k$ & Logical Ising chain\\
$\Hp$~\eqref{eq:penalty} & $x_b X_jX_{j+1}+z_b Z_jZ_{j+1}$ & Penalty, $j=1,3$\\
$G$~\eqref{eq:bond} & $a_b(Z_2+\operatorname{sgn}(J_{2b})Z_4)X_3^{(c)}$ & Second-order $ZZ$ bond\\
$D$~\eqref{eq:direct} & $-h_{2b-1}X_1X_3+h_{2b}X_1X_2$ & Transverse fields\\
 & $J_{2b-1}Z_2Z_3$ & Bond within $b$\\
 & $+|J_{2b}|(Z_1Z_2)^{(c)}$ & Cancels induced field\\
$V$ & $\sum_{\alpha=x,y,z}v_{i\alpha}\sigma_i^\alpha$ & Static field on qubit $i$\\[1.5pt]
\hline
\multicolumn{3}{@{}c@{}}{\begin{tabular}{c@{\hspace{15pt}}c@{\hspace{15pt}}c}
Logical spin & Physical form of $\bar X$ & Physical form of $\bar Z$\\
$2b-1$ & $-X_1X_3$ & $Z_1Z_2$\\
$2b$ & $X_1X_2$ & $Z_1Z_3$\\
\end{tabular}}
\end{tabular}
\end{ruledtabular}
\end{table}

\topic{Ising simulation with two-body interactions}
We apply Theorem~\ref{thm:main} to an open chain of $2n$ logical spins with arbitrary fixed real $J_k,h_k$,
\begin{equation}
 \Ht=\sum_{k=1}^{2n-1}J_k\bar Z_k\bar Z_{k+1}
     +\sum_{k=1}^{2n}h_k\bar X_k .
\label{eq:target}
\end{equation}
Bars denote logical operators. Each block $b$ encodes spins $2b-1,2b$ in four qubits~\cite{cao} with penalty
\begin{equation}
 \Hp=\sum_{b=1}^{n}\sum_{j=1,3}
 \bigl(x_bX_jX_{j+1}+z_bZ_jZ_{j+1}\bigr)^{(b)} .
\label{eq:penalty}
\end{equation}

\begin{table}[t]
\caption{\label{tab:freq}Allowed energy changes in units of $\omega=0.6$. For any chain length, $G$ shares no frequency with either $V$ or $D$. Only the 16 encoded states have zero energy for two blocks. Longer chains can have additional zero-energy states.}
\begin{ruledtabular}
\begin{tabular}{lcc}
Operator & Origin of $|\Delta E|$ & $|\Delta E|/\omega$\\
\hline
$G$ on A to B & $2|z_B\pm x_A|$ & $9,11$\\
$G$ on B to A & $2|z_A\pm x_B|$ & $3,7$\\
$V$ & $2x_b,2z_b,2|x_b\pm z_b|$ & $1,2,4,5,6,8,10,12$\\
$D$ & $0,4x_b,4z_b$ & $0,2,4,10,20$
\end{tabular}
\end{ruledtabular}
\end{table}

On each pair, $\ket{s,r}$ is a Bell state with $ZZ,XX$ eigenvalues $s,r=\pm1$ and energy $z_bs+x_br$. Opposite signs give four orthogonal states of zero block energy,
\begin{equation}
 \ket{s,r}_{12}\ket{-s,-r}_{34}.
\label{eq:block}
\end{equation}
Here $s,r$ label $\bar Z_{2b-1},\bar X_{2b}$. Tensoring blocks gives $W_0$. A local $Z$ flips $r$, $X$ flips $s$, and $Y$ flips both. For $z_b>x_b>0$ each changes the total energy. This proves (\ref{hyp:code}) and (\ref{hyp:detect}).

We next match the target Hamiltonian [condition (\ref{hyp:match})]. Table~\ref{tab:ising} gives the transverse fields directly. Within each block, the bond $\bar Z_{2b-1}\bar Z_{2b}$ reduces to $(Z_1Z_2)(Z_1Z_3)=Z_2Z_3$ on the code.

Across blocks $b,c=b+1$ the bond acts on four qubits. To generate $J\bar Z_{2b}\bar Z_{2c-1}$ we use $G=\sum_{b<n}G_b$. For $J=J_{2b}$ and $z_c>|x_b|$, choose
\begin{equation}
\begin{aligned}
G_b&=a_b\bigl(Z_2^{(b)}+\operatorname{sgn}(J)Z_4^{(b)}\bigr)X_3^{(c)},\\
a_b&=\sqrt{|J|(z_c^2-x_b^2)/z_c}.
\end{aligned}
\label{eq:bond}
\end{equation}

Applying each $ZX$ term once cancels the two $X$'s on $c$ and leaves $Z_2Z_4=-\bar Z_{2b}$ on $b$. The second logical $Z$ comes from the denominators. Both orders flip the same $ZZ$ sign in $c$, so the inverse energies sum to a multiple of the $\bar Z_{2c-1}$ eigenvalue [Eq.~\eqref{eq:denoms}]. The two paths that repeat a term together induce a field on $c$. Summing all four paths gives
\begin{equation}
 -P_0G_bRG_bW_0
 =W_0\bigl(J\bar Z_{2b}\bar Z_{2c-1}-|J|\bar Z_{2c-1}\bigr).
\label{eq:virtual}
\end{equation}
The field $+|J|\bar Z_{2c-1}$ in $D$ cancels the second term.

Can a stray field complete the return? With uniform penalties $(x,z)=(1,3)$~\cite{cao}, only 16 of 36 zero-energy states on two blocks encode inputs. Take $s=r=+1$ on both blocks in $\ket{i}$, $J_2=1$, $M=Z_2^AX_3^B$, and $E=Y_2^A$. The path $M$ then $E$ gives $0\to4\to0$, ending outside the code at block energies $(-6,+6)$. Reversing the order gives $0\to-8\to0$. The sign $EM=-ME$ makes the amplitudes add for $\ket{f}=ME\ket{i}$,
\begin{equation}
\left|\bra{f}(GRE+ERG)\ket{i}\right|
=\sqrt{\frac83}\left(\frac18+\frac14\right)=\sqrt{\frac38}.
\label{eq:mixed}
\end{equation}
For $V=\nu E$ the unwanted coupling is $|\nu|\sqrt{3/(8\lambda)}$.

To prevent this return, tune the $ZX$ energy changes $\pm2x_b\pm2z_c$. Choose $(2x_b,2z_b)/\omega$ as $(1,m)$ on odd blocks (A) and $(2,2m)$ on even blocks (B). For odd $m>2$, both $2m\pm1$ and $m\pm2$ are odd. At $m=3$, $m-2=1$ matches a $Z$ error on A. At $m=5$, all four harmonics avoid $V,D$, proving (\ref{hyp:separate}) and (\ref{hyp:odd}) (Table~\ref{tab:freq}). Keeping $z_B=3$ gives $\omega=0.6$ and
\begin{equation}
(x_A,z_A)=(0.3,1.5),\qquad (x_B,z_B)=(0.6,3).
\label{eq:alternating}
\end{equation}
The mixed path now gives $0\to5.4\to3$ [Fig.~\ref{fig:mechanism}(b)].

Returns through different bonds also vanish. Adjacent links have disjoint absolute harmonics $\{9,11\}$ and $\{3,7\}$, so their changes cannot sum to zero. Disjoint links commute, so for opposite changes the two orders have equal numerators and $1/e+1/(-e)=0$. Only Eq.~\eqref{eq:virtual} survives. After compensation we recover every bond without coupling to unused zero-energy states, proving (\ref{hyp:match}) (End Matter).

Varying $J_k,h_k$ reweights Pauli terms and cannot introduce frequencies absent from Table~\ref{tab:freq}. It can change the prefactor in Eq.~\eqref{eq:result}. For $|J|=1$, Eq.~\eqref{eq:bond} gives physical $ZX$ strengths $\sqrt{2.97\lambda}$ from A to B, $\sqrt{1.26\lambda}$ from B to A, and $\sqrt{8\lambda/3}$ for uniform penalties.

The same pattern works on rings with an even number of blocks. Odd rings force a link between like blocks. At a branch, bonds of opposite sign can violate (\ref{hyp:match}) by coupling the code to unused zero-energy states (Sec.~S5).

\topic{Numerical tests and resource costs}
On eight qubits [Fig.~\ref{fig:scaling}(a)] we average the infidelity from exact diagonalization over Haar-random logical inputs~\cite{pmm}, $t=0.1,0.2,\ldots,1$, and 16 shared samples of 24 independent static fields uniform on $[-0.1,0.1]$. The uncorrected pair gives larger errors than uniform SW throughout the scan ($2.60$ vs.\ $1.38$ in units of $10^{-7}$ at $\lambda=6400$).

\begin{table}[t]
\caption{\label{tab:data}Mean infidelity ($10^{-8}$) at $\lambda=3200$. Intervals use paired bootstrap samples. SW and one pulse give encoded outputs. Both pairs return to the bare code.}
\begin{ruledtabular}
\begin{tabular}{lrrr}
Setting & $V=0$ & Field on & 95\% interval\\ \hline
Uniform SW & 2.31 & 28.81 & $[24.28,33.51]$\\
Alternating SW & 1.67 & 2.78 & $[2.61,2.94]$\\
One pulse ($D$ off) & 9.24 & 10.34 & $[10.17,10.51]$\\
Uncorrected pair & 103.03 &104.13 & $[103.95,104.30]$\\
Corrected pair & 1.68 & 2.75 & $[2.59,2.91]$
\end{tabular}
\end{ruledtabular}
\end{table}

At $\lambda=3200$, alternating the penalties with SW dressing cuts the error tenfold (Table~\ref{tab:data}). The uncorrected pair retains $98.9\%$ of its error at $V=0$. Removing $V$ during pulses alone changes the mean by $4.2\times10^{-12}$. Using $D/4$ and shortening the main interval by $\tau/2$ cuts the error $37.9$-fold [Fig.~\ref{fig:scaling}(b)]. For $\lambda=800$ to $6400$ the corrected slope is $-2.016$ (95\% interval $[-2.019,-2.013]$). A sine-squared ramp gives similar accuracy (Sec.~S2).

At $t=1$, worst-input slopes are $-1.95$ on 12 qubits (full field) and $-1.99$ on 16 (restricted field). On 12 qubits we verify both link orientations and zero effective coupling from 64 codewords to all 132 unused zero-energy states (Sec.~S3). The \href{https://github.com/lifeisphy/one-pulse-ising}{simulation code} is available on GitHub.

For infidelity $\delta$ at fixed size and time, a penalty of order $\delta^{-1/2}$ and couplings of order $\delta^{-1/4}$ suffice. The uniform bare example requires orders $\delta^{-1}$ and $\delta^{-1/2}$ even at $V=0$ over a fixed interval (End Matter). For bounded local strengths, the state error is $O(n(1+t)/\lambda)$, so $\lambda=O(n(1+T)/\sqrt\delta)$ suffices (Sec.~S1).

Pulse height and duration tolerate $O(\lambda^{-1/2})$ relative errors, or $O(\lambda^{-3/2})$ in absolute time. With fixed compensation the main coupling needs $O(\lambda^{-1})$ relative precision. A fractional penalty mismatch $\Delta$ induces a logical field of order $\lambda\Delta$, requiring $\Delta=O(\lambda^{-2})$. A $0.1\%$ mismatch on one $ZZ$ pair gives mean infidelity $0.814$ at $t=1$, $\lambda=400$, $V=0$ (Sec.~S4).

\topic{Conclusion}
Frequency separation protects second-order interactions against detectable static errors. With one preparation pulse, the worst-case infidelity bound improves from $O(\lambda^{-1})$ to $O(\lambda^{-2})$ at fixed size and time. Ising simulations on 8, 12, and 16 qubits support this scaling. Errors within the code evade protection, and fluctuating fields can restore resonances. Future work could bound the error using the noise spectrum and design penalties that prevent leakage on branched lattices.

\noindent\emph{AI disclosure.---}\mbox{GPT-6.3 Astra} assisted with this work. The authors take full responsibility for the results.

\noindent\emph{Acknowledgments.---}K.G. and Q.Z. acknowledge funding from the Quantum Science and Technology--National Science and Technology Major Project (No.~2024ZD0301900), the National Natural Science Foundation of China (NSFC, Project Nos.~12347104 and 12305030), the Hong Kong Research Grants Council (RGC, Grant Nos.~17310926, \mbox{N\_HKU718/23}, and \mbox{R6010-23}), and the Guangdong Provincial Quantum Science Strategic Initiative (Grant No.~GDZX2503001).
\clearpage
\endgroup

\renewcommand{\bibfont}{\footnotesize}

\section*{End Matter}
\setlength{\abovedisplayskip}{3pt plus 1pt minus 1pt}
\setlength{\belowdisplayskip}{3pt plus 1pt minus 1pt}
\setlength{\belowdisplayshortskip}{3pt plus 1pt minus 1pt}
\setlength{\jot}{1.5pt}

\topic{Proof of Theorem~\ref{thm:main}}
If $H_\lambda A=A\Ht$, then $H_\lambda^m A=A\Ht^m$ and the exponential series gives $e^{-\ii H_\lambda t}A=Ae^{-\ii\Ht t}$. We need this identity only to accuracy $O(\ep^2)$, where $\ep=\lambda^{-1/2}$. Introduce the auxiliary map $A$ and expand its residual using $B=D+V$,
\begin{equation}
\begin{aligned}
A&=W_0+\ep A_1+\ep^2 A_2+\ep^3 A_3,\\
H_\lambda A-A\Ht&=(\ep^{-2}\Hp+\ep^{-1}G+B)A-A\Ht .
\end{aligned}
\end{equation}
The coefficient of $\ep^{-2}$ is $\Hp W_0=0$ by (\ref{hyp:code}). The next three coefficients have the form $\Hp A_j+Y_j$ for $j=1,2,3$. To see what the correction $A_j$ can achieve, use Eq.~\eqref{eq:inverse},
\[
 \Hp(-RY_j)+Y_j=-(I-P_0)Y_j+Y_j=P_0Y_j .
\]
Thus $A_j=-RY_j$ cancels every component at nonzero energy. Only $P_0Y_j$ has to vanish by design.

\emph{Order $\ep^{-1}$.} Here $Y_1=GW_0$. Condition (\ref{hyp:odd}) excludes zero frequency, so $P_0Y_1=0$ and $A_1=-RGW_0$. This is the component prepared by Eq.~\eqref{eq:pulse}.

\emph{Order one.} Now $Y_2=GA_1+BW_0-W_0\Ht$. Substituting $A_1$ gives
\[
 P_0Y_2=P_0(D-GRG)W_0-W_0\Ht+P_0VP_0W_0 .
\]
The last term vanishes by (\ref{hyp:detect}). The other two cancel precisely when (\ref{hyp:match}) holds, including the components outside the code. Since $RW_0=0$, the next corrections are
\begin{equation}
\begin{aligned}
 A_2&=-RY_2=(RGRG-RB)W_0,\\
 A_3&=-R(GA_2+BA_1-A_1\Ht).
\end{aligned}
\end{equation}

\emph{Order $\ep$.} With $P_0 A_1=0$, the residual at this order simplifies to
\[
\begin{aligned}
 P_0Y_3&=P_0(GA_2+BA_1-A_1\Ht)\\
 &=P_0(GRGRG-GRB-BRG)W_0 .
\end{aligned}
\]
The three-$G$ term vanishes by (\ref{hyp:odd}) and the mixed terms vanish by (\ref{hyp:separate}). These are exactly the paths excluded by Eq.~\eqref{eq:rule}. The exact remainder is
\begin{equation}
\begin{aligned}
H_\lambda A-A\Ht={}&\ep^2(GA_3+BA_2-A_2\Ht)\\
 &+\ep^3(BA_3-A_3\Ht).
\end{aligned}
\end{equation}
\emph{From amplitudes to infidelity.} All coefficients are uniformly bounded for $\norm V\le v$. Thus $\norm{H_\lambda A-A\Ht}=O(\ep^2)$. The corrections $A_2,A_3$ may depend on the unknown field. Because Eq.~\eqref{eq:dressed} already matches $A$ through order $\ep$, omitting them in the physical preparation costs only $\norm{\Wp-A}=O(\ep^2)$. To bound the accumulated error, differentiate
\begin{align*}
&\frac{d}{du}\bigl(e^{-\ii H_\lambda(t-u)}Ae^{-\ii\Ht u}\bigr)\\
&\quad=\ii e^{-\ii H_\lambda(t-u)}
  (H_\lambda A-A\Ht)e^{-\ii\Ht u}.
\end{align*}
Integration from $0$ to $t$ and unitarity bound the distance by $t\norm{H_\lambda A-A\Ht}$. Replacing $A$ at both endpoints costs at most $2\norm{\Wp-A}$, proving Eq.~\eqref{eq:bound}. For normalized vectors with overlap $z$ the identity $1-|z|^2=2-2\operatorname{Re}z-|1-z|^2$ bounds their infidelity by their squared distance. Squaring the uniform $O((1+t)/\lambda)$ estimate proves Eq.~\eqref{eq:result}.

\topic{Pulse and readout}
How much logical evolution occurs during preparation? Let $U_b$ be the ideal pulse in Eq.~\eqref{eq:pulse} with $bD$ in place of $D/4$. In scaled time $u=\lambda t$, the generator is $\Hp+\ep G/2+\ep^2 bD$ and the duration is $L=\lambda\tau=\pi/\omega$. Projecting onto zero energy gives
\begin{equation}
\begin{aligned}
P_0U_bW_0={}&W_0-\ii\tau P_0(bD-GRG/4)W_0\\
 &-\frac{1}{2\lambda}P_0GR^2GW_0+O(\ep^3).
\end{aligned}
\label{eq:phase2}
\end{equation}

In the interaction picture of $\Hp$, write $G_I(u)=e^{\ii\Hp u}G e^{-\ii\Hp u}$ and similarly for $D_I$. Since $P_0GP_0=0$, the term linear in $G$ vanishes. The Dyson series at order $\ep^2$ contains one application of $bD$ or two of $G/2$. Using $P_0D_I(u)W_0=P_0DW_0$ gives
\[
\begin{aligned}
P_0U_bW_0={}&W_0-\ii\ep^2 LbP_0DW_0\\
&-\frac{\ep^2}{4}\int_0^L du_1\int_0^{u_1}du_2\,
 P_0G_I(u_1)G_I(u_2)W_0\\
&+O(\ep^3).
\end{aligned}
\]
Both endpoints have zero penalty energy. The phase therefore accumulates only between the two transitions. Resolving the intermediate state into energy eigenspaces gives
\[
\begin{aligned}
 P_0G_I(u_1)G_I(u_2)W_0&=P_0G e^{-\ii\Hp(u_1-u_2)}GW_0\\
 &=\sum_{e\ne0}e^{-\ii e(u_1-u_2)}P_0G\Pi_e GW_0 .
\end{aligned}
\]

For a fixed delay $u=u_1-u_2$, the ordering $0\le u_2\le u_1\le L$ restricts the first transition to $0\le u_2\le L-u$. Integrating over $u_2$ gives the factor $L-u$. Integration by parts then yields
\begin{equation}
\begin{aligned}
I_e&=\int_0^L du_1\int_0^{u_1}du_2\,e^{-\ii e(u_1-u_2)}\\
&=\int_0^L du\int_0^{L-u}du_2\,e^{-\ii eu}
 =\int_0^L (L-u)e^{-\ii eu}\,du\\
&=-\frac{\ii L}{e}+\frac{\ii}{e}\int_0^L e^{-\ii eu}\,du
 =-\frac{\ii L}{e}+\frac{1-e^{-\ii e L}}{e^2}.
\end{aligned}
\label{eq:ordered}
\end{equation}
Since $e/\omega$ is odd by Eq.~\eqref{eq:frequencies}, $e^{-\ii eL}=-1$. With $\ep^2L=\tau$, each $P_0G\Pi_e GW_0$ has coefficient
\[
 -\frac{\ep^2}{4}I_e=\frac{\ii\tau}{4e}-\frac{1}{2\lambda e^2}.
\]
Summing $\Pi_e/e$ and $\Pi_e/e^2$ gives $R$ and $R^2$, respectively, recovering Eq.~\eqref{eq:phase2}. At $b=1/4$ the rotation is $-\ii\tau W_0\Ht/4$ by Eq.~\eqref{eq:match}.

For a uniform bound on the first-order remainder let $U_*=\exp(-\ii L\Hp)$. Duhamel's formula bounds the change from $D/4$ by $\ep^2 L\norm D/4$ and the remainder for $G/2$ by $\ep^2L^2\norm G^2/8$. These estimates and the finite polynomial for $A$ hold for all $\lambda\ge1$ without a convergence assumption.

As $U_*W_0=W_0$ and $U_*RGW_0=-RGW_0$, we have $\Up^2W_0=\Wp-\ep U_*RGW_0+O(\ep^2)=W_0+O(\ep^2)$. Also $\norm{\Up(V)-\Up}\le\tau v$. With $s=t-\tau/2\ge0$ and $\norm{e^{-\ii\Ht s}-e^{-\ii\Ht t}}\le\tau\norm\Ht/2$, Eq.~\eqref{eq:bound} yields
\begin{equation}
\begin{aligned}
&\norm{\Up(V)e^{-\ii H_\lambda s}\Up(V)W_0-W_0e^{-\ii\Ht t}}\\
&\hspace{65pt}=O((1+t)/\lambda).
\end{aligned}
\label{eq:return}
\end{equation}
For $0\le t<\tau/2$, returning the input immediately costs at most $t\norm\Ht$ in state distance. The phase adjustment improves the leading coefficient. Both pulse pairs have the same error exponent.

\section*{Checking Theorem~\ref{thm:main} for Ising chains}
For the open chain in Eq.~\eqref{eq:target}, fix any real $J_k,h_k$. The operators in Table~\ref{tab:ising} and the alternating coefficients in Eq.~\eqref{eq:alternating} are independent of $\lambda$.

\checkhyp{code}{Encoding}On a pair, use
\begin{equation}
\ket{s,r}=\frac{\ket{0\,u}+r\ket{1\,(1-u)}}{\sqrt2},
\qquad u=(1-s)/2 .
\label{eq:bell}
\end{equation}
These normalized states have distinct pairs of $ZZ,XX$ eigenvalues $(s,r)$ and are orthogonal. Equation~\eqref{eq:block} pairs opposite signs, so each block has energy
\[
 (z_bs+x_br)+(-z_bs-x_br)=0.
\]
Tensor products of these four orthonormal codewords give $W_0^\dagger W_0=I$ and $\Hp W_0=0$ on the whole chain.

\checkhyp{detect}{Error detection}
For $|v_{i\alpha}|\le a$, the $12n$ possible terms in Table~\ref{tab:ising} give $\norm V\le12na$ by the triangle inequality. The scaling tests use $a=0.1$ on eight qubits and $a=0.5$ on the longer chains (Sec.~S3). On a Bell pair, $Z$ reverses $r$, $X$ reverses $s$, and $Y$ reverses both. The changes in energy are
\[
 \Delta_Z=-2x_br,\quad \Delta_X=-2z_bs,\quad
 \Delta_Y=-2(x_br+z_bs).
\]
Each is nonzero since $z_b>x_b>0$. Every other pair retains its energy. Thus a single Pauli takes \emph{every} zero-energy product of Bell states to nonzero energy. These products span $\operatorname{ran}P_0$, including any unused states. By linearity $P_0VP_0=0$.

\checkhyp{separate}{Frequency separation}
We compare absolute energy changes in units of $\omega=0.6$. The changes above give $1,2,4,5,6,8,10,12$ for single-qubit errors. In $D$, both $X_1X_2$ and $Z_1Z_2$ commute with $\Hp$. The term $X_1X_3$ flips the two $ZZ$ signs, giving $0,\pm4z_b$. Likewise $Z_2Z_3$ gives $0,\pm4x_b$. Thus $D$ allows only $0,2,4,10,20$ in these units.

A $ZX$ link flips one $XX$ sign in $b$ and one $ZZ$ sign in $c=b+1$. For the two orientations we obtain
\[
 \frac{2|z_c\pm x_b|}{\omega}
 =\begin{cases}
 |10\pm1|\in\{9,11\},&\text{A to B},\\
 |5\pm2|\in\{3,7\},&\text{B to A}.
 \end{cases}
\]
Neither set intersects the frequencies of $V$ or $D$, as recorded in Table~\ref{tab:freq}. For any sum of Pauli operators,
\[
 \mathcal F\Bigl(\sum_j c_j P_j\Bigr)
 \ \subseteq\ \bigcup_j\mathcal F(P_j).
\]
Indeed, if every $\Pi_{e'}P_j\Pi_e$ vanishes, then so does their weighted sum. Changing $J_k,h_k$ can remove frequencies, but cannot introduce any outside Table~\ref{tab:freq}.

\checkhyp{odd}{Odd harmonics}
Every link frequency is an odd multiple of $\omega$. This excludes zero frequency in $G$ and a return to zero in three steps. Moreover, for $\tau=\pi/(\lambda\omega)$ and any energy $e$ reached by $G$ from zero,
\[
 e^{-\ii\lambda e\tau}=e^{-\ii\pi e/\omega}=-1.
\]
Equation~\eqref{eq:phase} thus gives the factor $-1/(\sqrt{\lambda}\,e)$ required in Eq.~\eqref{eq:dressed}. The corrected runs apply $G/2$ in place of $G$ and $D/4$ in place of $D$ during both pulses, with the same static $V$ throughout. Each pulse differs from $\Up$ by at most $\tau v$ in norm. The main interval lasts $t-\tau/2$, as in Eq.~\eqref{eq:return}.

\checkhyp{match}{Target matching}
The preceding checks constrain the energies of the paths. We must still compute their amplitudes. To separate the two requirements in Eq.~\eqref{eq:match}, write $P_{\rm c}=W_0W_0^\dagger$ for the code projector. Since $P_0W_0=W_0$, the difference $P_0-P_{\rm c}$ projects onto the unused zero-energy states. Hence (\ref{hyp:match}) is equivalent to the pair of equations
\[
\begin{aligned}
 W_0^\dagger(D-GRG)W_0&=\Ht,\\
 (P_0-P_{\rm c})(D-GRG)W_0&=0 .
\end{aligned}
\]
Indeed, multiplying the first equality by $W_0$ on the left and adding the second recovers Eq.~\eqref{eq:match}. In the twelve-qubit test the first line fixes a $64\times64$ matrix. The second checks all $132\times64$ amplitudes from the code to the remaining zero-energy states. These tests can give different answers. In the example of Sec.~S5 an A block feeds two B blocks with couplings $+1$ and $-1$. The first equality holds, yet the second matrix has an entry of magnitude $0.2$. Increasing $\lambda$ leaves this matrix element unchanged. We therefore keep the full output of each path in the open chain.

\topic{Step 1. Direct fields and bonds within a block}
From Eq.~\eqref{eq:bell} one finds
\[
 Z_1\ket{s,r}=\ket{s,-r},\qquad
 X_1\ket{s,r}=r\ket{-s,r}.
\]
In Eq.~\eqref{eq:block}, $Z_1Z_3$ thus flips $r$ on the first pair and $-r$ on the second. It preserves the code and acts as $\bar Z_{2b}$ in the logical $\bar X_{2b}$ basis. Likewise $X_1X_3$ flips both $ZZ$ signs with factor $r(-r)=-1$, so $-X_1X_3$ implements $\bar X_{2b-1}$. The first pair supplies the two diagonal operators $Z_1Z_2$ and $X_1X_2$ with eigenvalues $s$ and $r$. In particular,
\[
 \bar Z_{2b-1}\bar Z_{2b}\ \longmapsto\
 (Z_1Z_2)(Z_1Z_3)=Z_2Z_3 .
\]
This accounts for all fields and every bond with odd index. We also include a field on the first spin of each receiving block, whose coefficient we derive below,
\begin{equation}
\begin{aligned}
D={}&\sum_{b=1}^{n}\bigl(-h_{2b-1}X_1X_3+h_{2b}X_1X_2\\
 &\hspace{54pt}+J_{2b-1}Z_2Z_3\bigr)^{(b)}\\
 &+\sum_{b<n}|J_{2b}|(Z_1Z_2)^{(b+1)} .
\end{aligned}
\label{eq:direct}
\end{equation}
Every summand preserves the code, so $P_0DW_0=DW_0$ and $(P_0-P_{\rm c})DW_0=0$.

\topic{Step 2. The four paths across one bond}
The missing interaction joins the last spin of $b$ to the first spin of $c=b+1$. Its target strength is $J=J_{2b}$. We first allow independent real amplitudes $\alpha,\beta$ for the two physical couplings,
\[
 G_b=\alpha M+\beta N,\quad
 M=Z_2^{(b)}X_3^{(c)},\quad N=Z_4^{(b)}X_3^{(c)} .
\]
In Eq.~(D10) of Ref.~\cite{cao}, blocks $1,2$ correspond to $b,c$, and $g_x^{(1)}=x_b$, $g_z^{(2)}=z_c$. We derive its action on a codeword $\ket{i}$ to see which paths supply each logical operator.

Let $r$ be the first $XX$ sign in $b$ and $s$ the first $ZZ$ sign in $c$. They belong to different blocks. The two $XX$ energies in $b$ are $rx_b,-rx_b$. Applying $M$ reverses the first, changing the energy by $-2rx_b$. Applying $N$ reverses the second, changing it by $2rx_b$. Both flip the second $ZZ$ sign in $c$ from $-s$ to $s$, adding $2sz_c$. Starting at total energy zero, the intermediate energies are therefore
\[
 e_M=2(sz_c-rx_b),\qquad e_N=2(sz_c+rx_b).
\]
Since $z_c>|x_b|$, both are nonzero. For example, $RM\ket{i}=M\ket{i}/e_M$. The denominator depends on the \emph{first} operation in each path. The minus sign comes from the second-order energy denominator $0-e$.

\begin{center}
\small
\renewcommand{\arraystretch}{1.12}
\begin{tabular*}{\columnwidth}{@{\extracolsep{\fill}}ccc@{}}
\hline\hline
Path & Energy & Term in $-G_bRG_b\ket{i}$\\
\hline
$M\to M$ & $e_M$ & $-\alpha^2\ket{i}/e_M$\\
$N\to N$ & $e_N$ & $-\beta^2\ket{i}/e_N$\\
$M\to N$ & $e_M$ & $-\alpha\beta NM\ket{i}/e_M$\\
$N\to M$ & $e_N$ & $-\alpha\beta MN\ket{i}/e_N$\\
\hline\hline
\end{tabular*}
\end{center}

The first two paths return $\ket{i}$ since $M^2=N^2=I$. In the last two, $M$ and $N$ commute and the two $X_3^{(c)}$ factors cancel. On block $b$, the two $ZZ$ signs are opposite, hence $Z_1Z_2Z_3Z_4=-I$ on the code. Consequently
\[
 MN\ket{i}=(Z_2 Z_4)^{(b)}\ket{i}
          =-(Z_1 Z_3)^{(b)}\ket{i}.
\]
This is $-\bar Z_{2b}$ by Step 1. All four paths thus end in the code, proving the second requirement for a single bond.

\topic{Step 3. The second spin and the compensating field}
The operator product acts only on $b$. The dependence on $c$ survives because the intermediate energy contains $s$. Using $s^2=r^2=1$,
\begin{equation}
\begin{aligned}
 \frac{1}{e_M}+\frac{1}{e_N}
 &=\frac{(sz_c+rx_b)+(sz_c-rx_b)}
          {2[(sz_c)^2-(rx_b)^2]}\\
 &=\frac{s z_c}{z_c^2-x_b^2}.
\end{aligned}
\label{eq:denoms}
\end{equation}
For example, on an A to B link with $r=s=1$, the two energies are $5.4$ and $6.6$. Their inverse sum is $1/2.97$. Reversing $r$ merely exchanges the two energies. Reversing $s$ changes the sign of the sum. Thus the sum measures precisely the first logical $Z$ of $c$.

The difference $1/e_M-1/e_N$ similarly equals $r x_b/(z_c^2-x_b^2)$. In particular the first two rows of the table give
\[
 -\frac{\alpha^2}{e_M}-\frac{\beta^2}{e_N}
 =-\frac{(\alpha^2+\beta^2)s z_c+(\alpha^2-\beta^2)r x_b}
         {2(z_c^2-x_b^2)} .
\]
Equal magnitudes eliminate the unwanted $r$ dependence, which would act as an extra $\bar X_{2b}$ field. Choose $\alpha=a_b$ and $\beta=\eta a_b$ with $\eta=\operatorname{sgn}(J)$ for $J\ne0$. The last two rows give $-\eta a_b^2(1/e_M+1/e_N)MN$. On each codeword $MN$ acts as $-\bar Z_{2b}$ and $s$ is the eigenvalue of $\bar Z_{2c-1}$. Since the codewords form a basis, adding all four terms gives the operator identity
\begin{equation}
\begin{aligned}
 -P_0G_bRG_bW_0
 &=W_0\frac{a_b^2z_c}{z_c^2-x_b^2}
     (\eta\bar Z_{2b}\bar Z_{2c-1}-\bar Z_{2c-1})\\
 &=W_0(J\bar Z_{2b}\bar Z_{2c-1}-|J|\bar Z_{2c-1}).
\end{aligned}
\label{eq:onebond}
\end{equation}
The second line uses $a_b^2=|J|(z_c^2-x_b^2)/z_c$ from Eq.~\eqref{eq:bond}. For $J=0$ we omit the link. The last sum in Eq.~\eqref{eq:direct} supplies $+|J|(Z_1Z_2)^{(c)}$, which acts as $+|J|\bar Z_{2c-1}$. The field cancels for either sign of $J$, leaving the desired interaction at its prescribed strength.

\topic{Step 4. Paths involving two different bonds}
With $G=\sum_b G_b$, the second-order expression contains both types of paths,
\[
 GRG=\sum_b G_bRG_b+
 \sum_{b<d}(G_bRG_d+G_dRG_b).
\]
Equation~\eqref{eq:onebond} accounts for the first sum. To analyze the second, start at zero energy. If the first coupling changes the energy by $e$, the resolvent multiplies by $1/e$ without changing the energy. To survive $P_0$, the second coupling must then change the energy by $-e$.

\emph{Adjacent bonds.} Consecutive links have opposite orientations. One has absolute frequencies $9\omega,11\omega$ and the other $3\omega,7\omega$. No pair can sum to zero. Each ordering therefore vanishes after projection.

\emph{Disjoint bonds.} Opposite changes are possible. Resolve each coupling into components $G_{b,e}=\sum_f\Pi_{f+e}G_b\Pi_f$. As $\Hp$ is a sum over blocks, the energy difference depends only on the two blocks touched by $G_b$. Summing over all spectator energies gives the identity there. Thus $G_{b,e}$ commutes with $G_{d,-e}$. The two orders have intermediate energies $e$ and $-e$, respectively, and their contributions cancel,
\[
 P_0\left(\frac{G_{d,-e}G_{b,e}}{e}
          +\frac{G_{b,e}G_{d,-e}}{-e}\right)W_0=0 .
\]
This cancellation holds for every final zero-energy state, including those outside the code.

\topic{Step 5. Assembling the chain}
Combining Steps 1--4 gives
\[
\begin{aligned}
 P_0(D-GRG)W_0=W_0\bigg[&
 \sum_{k=1}^{2n}h_k\bar X_k+
 \sum_{b=1}^{n}J_{2b-1}\bar Z_{2b-1}\bar Z_{2b}\\
 &+\sum_{b=1}^{n-1}J_{2b}\bar Z_{2b}\bar Z_{2b+1}\bigg]
 =W_0\Ht .
\end{aligned}
\]
The two bond sums cover each nearest-neighbor pair once. The overall factor $W_0$ shows that the image lies entirely in the code. This proves both requirements of (\ref{hyp:match}) and completes the proof of Eq.~\eqref{eq:result} for the alternating open chain.

\topic{Numerical verification}
For $J_k=1$, $h_k=0.4$, we checked Eq.~\eqref{eq:match} and both identities in Eq.~\eqref{eq:rule} from each codeword into the entire zero-energy space. On 8, 12, and 16 qubits this space has dimension 16, 196, and 2256, respectively, compared with 16, 64, and 256 encoded states. The largest absolute residual entry was below $6\times10^{-16}$ (Sec.~S3). For comparison, the uniform two-block example violates (\ref{hyp:separate}). In Eq.~\eqref{eq:mixed} a $ZX$ link can change the energy by $4$ and a $Y$ error by $-4$. The resulting mixed term has magnitude $\sqrt{3/8}$ before the factor in Eq.~\eqref{eq:cross}.

\topic{What the symmetry protects}
Write $S_X^b$ and $S_Z^b$ for products of all four $X$ or $Z$ operators in block $b$. Both signs are $-1$ on that block's code. The operators
\[
 S_Z^1,\quad S_X^b S_Z^{b+1}\quad(1\le b<n),\quad S_X^n
\]
commute with $\Hp,D,G$. A bond flips the two signs in one product together. Each single-site Pauli $E$ anticommutes with at least one listed operator. Its matrix elements within the prepared code therefore vanish exactly, $\Wp^\dagger E\Wp=0$. Since $R$ shares the symmetry, $W_0^\dagger(GRE+ERG)W_0=0$ even for uniform penalties. The danger is transfer to \emph{other} zero-energy states. This is why Eq.~\eqref{eq:rule} uses $P_0$ on both sides.

\topic{Chain length}
For the alternating chain all nonzero energies of $\Hp$ have magnitude at least $\omega$. For bounded coefficients per site, $\norm R\le1/\omega$ and $\norm G,\norm B,\norm{\Ht}=O(n)$ give $\norm{A_j}=O(n^j)$. The pulse remainder then scales as $O(n^2/\lambda)$. A conservative bound on the total amplitude error for $\sqrt{\lambda}\ge n$ is thus $O((n^2+tn^4)/\lambda)$. Only overlapping local terms contribute to commutators, giving the stronger bound in Sec.~S1.

\topic{Two short-time lower bounds}
For bare input and $t=c/\lambda$, the amplitude in a sector of energy $e\ne0$ is
\begin{equation}
\Pi_e e^{-\ii H_\lambda t}W_0
 =\ep\,\frac{e^{-\ii ec}-1}{e}\Pi_e GW_0+O(\ep^2).
\end{equation}
The ideal output has no support in this sector, so its population lower bounds the infidelity. A nonzero transition and $ec\notin2\pi\mathbb Z$ give an $\Omega(\lambda^{-1})$ bound. For the uniform example, only $M$ reaches $e=4$ from $\ket{i}$, with squared matrix element $8/3$. At $c=\pi/4$ the leading leakage probability is $4(8/3)/(16\lambda)=2/(3\lambda)$.

For alternating penalties take the two static fields $V_\pm=\pm\nu Z_1^{(1)}$ for fixed $0<\nu\le v$ and any common isometry $W=W_0+O(\ep)$. Choose a logical product input with $s=r=+1$ on the first block. The field sends the bare vector to energy $e=-2x_1=-\omega$. Write $U_\pm$ for the corresponding propagators at $t=c/\lambda$, $c=\pi/\omega$. In rescaled time the two Hamiltonians first differ at order $\ep^2$, giving
\begin{equation}
\begin{aligned}
\Pi_e(U_+-U_-)W\ket{\psi}
 &=
 \frac{2\nu}{\lambda}\frac{e^{-\ii ec}-1}{e}
 Z_1^{(1)}W_0\ket{\psi}\\
 &\quad+O(\lambda^{-3/2}).
\end{aligned}
\end{equation}
Let $\ket{y}=We^{-\ii\Ht t}\ket{\psi}$ and $Q_y=I-\ket{y}\bra{y}$. The full difference of the two outputs is $O(\ep^2)$ by Duhamel's formula. As $\norm{\Pi_e\ket{y}}=O(\ep)$, inserting $Q_y$ after evolution changes the displayed difference by $O(\ep^3)$. Its norm is at least $4\nu/(\lambda\omega)-O(\ep^3)$. By the triangle inequality one output has orthogonal component at least half this large, hence
\begin{equation}
\max_{\pm}\err_T(W;V_\pm)
\ge \frac{4\nu^2}{\lambda^2\omega^2}-O(\lambda^{-5/2}).
\end{equation}
Both times lie within any fixed $[0,T]$, $T>0$, for large $\lambda$. This lower bound concerns a common isometry for the two signs at both endpoints. A field-dependent preparation followed by physical readout is outside that assertion.

\end{document}


\title{Supplemental Material for\texorpdfstring{\\}{ }Error Suppression by Frequency Separation in Perturbative Quantum Simulation}
\author{Kaiyi Guo}
\author{Qi Zhao}
\email{zhaoqi@cs.hku.hk}
\affiliation{QICI Quantum Information and Computation Initiative, School of Computing and Data Science,\\
The University of Hong Kong, Pokfulam Road, Hong Kong SAR, China}

\begin{abstract}
For $H_\lambda=\lambda\Hp+\sqrt{\lambda}\,G+D+V$, we derive the chain-length dependence of the error (Sec.~\ref{sec:size}) and the condition for smooth pulses to prepare the virtual amplitudes (Sec.~\ref{sec:ramps}). We then test the worst logical inputs on longer chains (Sec.~\ref{sec:chains}), quantify phase and calibration errors (Sec.~\ref{sec:control}), and examine which geometries and noise sources can defeat the protection (Sec.~\ref{sec:limits}).
\end{abstract}
\maketitle
\setlength{\abovedisplayskip}{5pt plus 2pt minus 2pt}
\setlength{\belowdisplayskip}{5pt plus 2pt minus 2pt}
\setlength{\belowdisplayshortskip}{4pt plus 2pt minus 1pt}
\setlength{\dbltextfloatsep}{10pt plus 2pt minus 2pt}
\setlength{\textfloatsep}{11pt plus 2pt minus 2pt}
\setlength{\jot}{2pt}
\setlength{\floatsep}{9pt plus 2pt minus 2pt}
\setlength{\dblfloatsep}{9pt plus 2pt minus 2pt}

\section{Error growth with chain length}\label{sec:size}
The alternating chain encodes $2n$ spins in $n$ four-qubit blocks. The estimate in the End Matter counts products on unrelated blocks and gives a term of order $tn^4/\lambda$. Local commutators give a state error bounded by $Cn(1+t)/\lambda$. For $\lambda\ge1$, $C$ depends only on the penalty pattern and uniform bounds on local couplings, fields, and errors.

\topic{Penalty sectors}
Write $\Hp=\sum_e e\Pi_e$ and $P_0=\Pi_0$. The isometry $W_0$ embeds the logical states in the zero-energy space. The operator $R=\sum_{e\ne0}\Pi_e/e$ is the inverse of $\Hp$ on its nonzero sectors and vanishes on $P_0$. We use $P_0VP_0=0$ and the matching condition
\[
 P_0(D-GRG)W_0=W_0\Ht .
\]
The latter fixes the logical interactions and excludes transitions to unused zero-energy states.

\topic{Local rotations}
Put $B=D+V$, $\ep=\lambda^{-1/2}$, and $h=\Hp+\ep G+\ep^2B$. Decompose each local term $X$ according to its signed energy changes, $X=\sum_f X_f$, so $[\Hp,X_f]=fX_f$. Because the penalty is a sum over disjoint pairs, decomposing $X$ requires only the pairs it touches. Define
\begin{equation}
\begin{aligned}
\mathcal D(X)&=X_0,\qquad
\mathcal S(X)=-\sum_{f\ne0}X_f/f,\\
[\Hp,\mathcal S(X)]&=\mathcal D(X)-X .
\end{aligned}
\label{eq:local}
\end{equation}
For Hermitian $X$, $\mathcal S(X)$ is anti-Hermitian. Nonzero frequencies have magnitude at least $\omega$. For terms of bounded support these maps preserve bounded local norms and bounded range. A fixed-depth nested commutator of such sums has norm $O(n)$ because for each initial term only a bounded number of overlapping terms survive at each step. This is the locality principle of the \href{https://doi.org/10.1016/j.aop.2011.06.004}{local Schrieffer--Wolff expansion}.

\topic{Terms through third order}
Set $S=\mathcal S(G)$, so $[\Hp,S]=-G$. Expanding $e^{-\ep S}h e^{\ep S}$ and collecting powers gives $\Hp+\ep^2 C_2+\ep^3 C_3+O(n\ep^4)$ with
\begin{equation}
\begin{aligned}
 C_2&=B+\tfrac12[G,S],\\
 C_3&=[B,S]+\tfrac13[[G,S],S].
\end{aligned}
\label{eq:orders}
\end{equation}
The coefficients in Eq.~\eqref{eq:orders} follow by substituting $[\Hp,S]=-G$ in the second and third commutators. Frequencies add under multiplication. The mixed term $[B,S]$ has no zero frequency because $B$ and $G$ have disjoint frequencies. Three odd harmonics cannot sum to zero, so the other term also vanishes under $\mathcal D$. Hence $\mathcal D(C_3)=0$. Since $SP_0=-RGP_0$ and $P_0S=P_0GR$, we obtain $\tfrac12 P_0[G,S]P_0=-P_0GRGP_0$. Hence $\mathcal D(C_2)W_0=P_0(B-GRG)W_0=W_0\Ht$.

The next rotation has exponent $\ep^2\mathcal S(C_2)$. Its commutator with $\Hp$ cancels the nonzero frequencies of $C_2$ and its commutator with $\ep^2 C_2$ starts at order $\ep^4$. The last rotation removes $C_3$ by the same identity. With $Z=e^{\ep S}e^{\ep^2\mathcal S(C_2)}e^{\ep^3\mathcal S(C_3)}$ this yields
\begin{equation}
\norm{Z^\dagger H_\lambda Z-\lambda\Hp-\mathcal D(C_2)}
 \le C_1 n/\lambda .
\label{eq:remainder}
\end{equation}
At each rotation use Taylor's formula with integral remainder. The first omitted commutator is conjugated by a unitary, preserving its $O(n)$ bound. Later rotations preserve the norms of earlier remainders. Only finitely many commutators enter, with $\ep\le1$.

\begin{table*}[t]
\caption{\label{tab:ramps}Pulse profiles for eight qubits with uniform and alternating penalties. Each entry averages the infidelity at $\lambda=3200$ over the ten times for the first static field in Fig.~2 of the Letter. Slopes are fitted at four penalty strengths from 800 to 6400. The duration of one ramp is $l/\lambda$ and the excess time is the laboratory duration minus $t$. Both spectra use $\tau=\pi/(0.6\lambda)$.}
\begin{ruledtabular}
\begin{tabular}{lccrrrr}
 & & & \multicolumn{2}{c}{Uniform penalties} & \multicolumn{2}{c}{Alternating penalties}\\
\cline{4-5}\cline{6-7}
Profile & Edge time ($l/L$) & Excess time ($\tau$) & Mean infidelity & Slope & Mean infidelity & Slope\\ \hline
Half height & 1 & 1.50 & $3.28\times10^{-5}$ & $-1.13$ & $2.71\times10^{-8}$ & $-2.01$\\
Linear rises & 1.4 & 1.97 & $1.47\times10^{-6}$ & $-0.96$ & $2.63\times10^{-8}$ & $-2.00$\\
Sine squared & 1 & 1.25 & $2.28\times10^{-7}$ & $-1.15$ & $2.61\times10^{-8}$ & $-2.00$\\
Sine squared & 3 & 3.75 & $2.15\times10^{-7}$ & $-1.17$ & $2.65\times10^{-8}$ & $-2.01$
\end{tabular}
\end{ruledtabular}
\end{table*}

\topic{Endpoints}
The last two rotations change $Z$ by $O(n\ep^2)$ in norm. The two controls during a pulse are $G/2$ and $D/4$ in place of $G$ and $D$. Over the scaled duration $L=\pi/\omega$ the pulse is
\[
 \Up(V)=e^{-\ii L[\Hp+\ep G/2+\ep^2(D/4+V)]}.
\]
Conjugating by $e^{\ep S/2}$ and applying Duhamel's formula gives $\Up(V)=e^{\ep S/2}U_*e^{-\ep S/2}+O(n\ep^2)$, with $U_*=e^{-\ii L\Hp}$. Odd harmonics give $U_*SU_*^\dagger=-S$. Hence $\Up(V)=e^{\ep S}U_*+O(n\ep^2)$, so both $\Up(V)W_0$ and $\Up(V)^\dagger W_0$ approximate $ZW_0$ to $O(n/\lambda)$. Because $\Hp W_0=0$ and $\mathcal D(C_2)W_0=W_0\Ht$, Eq.~\eqref{eq:remainder} bounds $\norm{H_\lambda ZW_0-ZW_0\Ht}$. Integrating as in Eq.~(15) of the Letter costs $C_1 nt/\lambda$ in distance. For the two forward pulses we use a main interval $t-\tau/2$ when $t\ge\tau/2$, where $\tau=L/\lambda$. For $t<\tau/2$ we return the input immediately. The timing error is at most $\tau\norm{\Ht}/2=O(n/\lambda)$. Since infidelity is bounded by squared state distance, minimizing fidelity over inputs and $0\le t\le T$ gives
\[
 1-F_{\rm min}=O\!\left(\frac{n^2(1+T)^2}{\lambda^2}\right).
\]

\newpage
\section{Smooth preparation pulses}\label{sec:ramps}
The half-height pulse in Eq.~(10) of the Letter prepares the virtual component $-\ep RGW_0$. A smooth pulse can do the same if the rate of change of its envelope has vanishing Fourier components at the transition frequencies of $G$. We derive this condition and compare four pulse shapes at equal target times.

\topic{The first-order condition}
Use scaled time $u=\lambda t$, set $L=\pi/\omega$, and let the envelope $g$ rise from zero to one over $[0,l]$. The generator of the preparation step is
\[
 h_g(u)=\Hp+\ep g(u)G+\ep^2[g(u)^2D+V] .
\]
Write $U_g$ for its propagator from $0$ to $l$. For fixed $l$, only the term proportional to $G$ contributes at order $\ep$. A transition at $u$ acquires phase $e^{-\ii e(l-u)}$ before the end of the pulse. Since $\partial_u e^{-\ii e(l-u)}=\ii e\,e^{-\ii e(l-u)}$, integration by parts gives, for $e\ne0$,
\begin{equation}
\begin{aligned}
 &\Pi_e U_gW_0\\
 &=-\ii\ep\int_0^l g(u)e^{-\ii e(l-u)}\,du\,\Pi_e GW_0+O(\ep^2)\\
 &=-\frac{\ep}{e}\left[1-e^{-\ii el}\Phi_e\right]\Pi_e GW_0+O(\ep^2),\\
 &\hspace{4em}\Phi_e=\int_{[0,l]}e^{\ii eu}\,dg(u).
\end{aligned}
\label{eq:amplitude}
\end{equation}
The boundary term uses $g(0^-)=0$ and $g(l^+)=1$, so $dg$ includes jumps at both ends. If $\Phi_e=0$ for every $e$ with $\Pi_e GW_0\ne0$, Eq.~\eqref{eq:amplitude} gives the desired coefficient $-\ep/e$ at first order.

\topic{Two equal rises}
For the half-height pulse, $g$ jumps by $1/2$ at $0$ and again at $L$. This gives
\[
 \Phi_e=\tfrac12(1+e^{\ii eL}).
\]
It vanishes for odd $e/\omega$. Identical smoothing multiplies $\Phi_e$ by a common Fourier factor, preserving the zeros. Our linear rises last $0.4L$ each and start at $0,L$.

\topic{Sine-squared pulse}
For $g(u)=\sin^2(\pi u/2l)$, the derivative is $g'(u)=(\pi/2l)\sin(\pi u/l)$. Integrating gives
\begin{equation}
\Phi_e=\frac{1+e^{\ii el}}{2[1-(el/\pi)^2]} .
\label{eq:sine}
\end{equation}
At $el=\pm\pi$ the limit is $\pm\ii\pi/4$. All other odd multiples of $\pi$ are zeros. Thus both $l=L$ and $3L$ work for $|e|/\omega=3,7,9,11$.

\begin{figure*}[t]
\centering
\includegraphics[width=.91\textwidth]{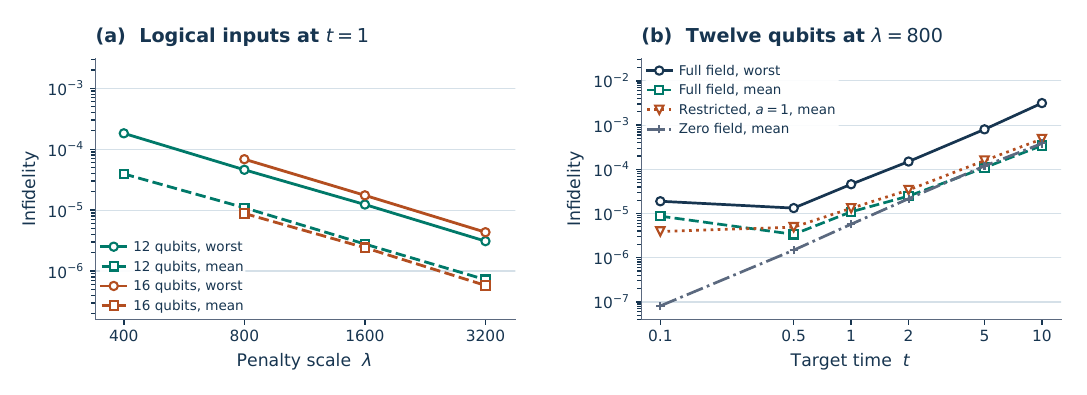}
\caption{\label{fig:chains}Longer Ising chains with the corrected pulse pair, $J_k=1$ and $h_k=0.4$. (a) Mean and worst-input infidelities at $t=1$ for one static field per chain length. The worst-input slopes are $-1.95$ for 12 qubits (full field) and $-1.99$ for 16 qubits (restricted field). (b) Time dependence for 12 qubits at $\lambda=800$. Each worst-case value maximizes over logical inputs at the indicated field and time.}
\end{figure*}

\topic{Equal target times}
Both the direct term and the second-order virtual interaction have weight $g^2$ during a ramp. For readout we reverse the profile. To account for logical evolution during both ramps we choose
\[
 t_{\rm main}=t-\frac{2}{\lambda}\int_0^l g(u)^2\,du .
\]
The laboratory duration is $t_{\rm main}+2l/\lambda$. The half-height pulse gives $\int_0^L g^2du=L/4$ and shortens the main interval by $\tau/2$. For $g(u)=\sin^2(\pi u/2l)$ the integral is $3l/8$, giving an excess of $5l/(4\lambda)$. For a rapid smooth ramp some phases of order $1/\lambda$ can remain.

Table~\ref{tab:ramps} shows that all four profiles give slopes close to $-2$ for alternating penalties. With uniform penalties the slopes remain close to $-1$. A degree-16 Taylor propagator uses scaled steps $\le1/12$ on varying segments. Halving the step changes the six smooth preparation maps at $\lambda=3200$ by less than $10^{-13}$ in operator norm.

\topic{Other spectra}
Even without odd harmonics one can suppress the preparation error at fixed size. For the finite set of nonzero transition energies of $G$, take $g'$ to be the convolution of $m$ uniform densities of width $w>0$. Then $|\Phi_e|\le q^m$ with $q=\max_{e\ne0}|\sin(ew/2)/(ew/2)|<1$. Choosing $m=O(\log\lambda)$ makes $|\Phi_e|\le\ep$ and $l=mw$. In the frame $e^{\ep g S}$ of Sec.~\ref{sec:size}, the generator is
\[
 \Hp-\ii\ep g'S+\ep^2[g^2(D+[G,S]/2)+V]+O(\ep^3).
\]
In the interaction picture of $\Hp$ the derivative term integrates to $O(\ep^2)$ on the input. The zero-frequency term on the input gives the logical phase generator $\Ht\int g^2du/\lambda$ by Eq.~(4) of the Letter. At nonzero frequency $f$ the integral of $g^2 e^{\ii fu}$ is bounded by $2/|f|$ by integration by parts and monotonicity. The Dyson remainder is $O((\ep+\ep^2l)^2)$ since $\int|g'|=1$. After accounting for the target phase, this gives $O(1/\lambda)$ preparation error in time $O(\log\lambda/\lambda)$, assuming $G$ has no zero frequency and the matching and detection identities hold. Mixed resonances during the main evolution still require separate control.

\newpage
\section{Worst inputs on longer chains}\label{sec:chains}
We check that the effective interaction preserves the code and test inverse-square scaling for the least favorable logical input at fixed field and time.

\topic{Transitions out of the code}
Three blocks suffice to test both bond orientations. Their 196 zero-energy states include 64 codewords and 132 unused states. For four blocks the corresponding counts are 2256, 256, and 2000. With $P_{\rm code}=W_0W_0^\dagger$, condition (v) of Theorem~1 requires both
\[
\begin{aligned}
 W_0^\dagger(D-GRG)W_0&=\Ht,\\
 (P_0-P_{\rm code})(D-GRG)W_0&=0 .
\end{aligned}
\]
For three blocks, the second line checks $132\times64$ additional amplitudes. We checked the matching identity, both mixed orders summed, and the three-coupling term from every code basis vector into \emph{all} zero-energy states. For each single-site Pauli and for $D$, the largest absolute entry of any residual was below $6\times10^{-16}$ on the alternating open chains of two to four blocks.

\topic{Mean fidelity and leakage}
The output map $Y$ and its overlap $K$ with the ideal evolution are
\[
\begin{aligned}
 Y&=\Up(V)e^{-\ii H_\lambda(t-\tau/2)}\Up(V)W_0,\\
 K&=e^{\ii\Ht t}W_0^\dagger Y .
\end{aligned}
\]
For a unit input the fidelity is $|\langle\psi|K|\psi\rangle|^2$. At logical dimension $d=4^n$, the second Haar moment of $\ket{\psi}\langle\psi|$ is $(I+\mathrm{Swap})/[d(d+1)]$. Contracting with $K\otimes K^\dagger$ gives the mean fidelity. The first moment $I/d$ gives the mean population of unused zero-energy states. Thus
\begin{equation}
\begin{aligned}
 \overline F&=\frac{\tr(K^\dagger K)+|\tr K|^2}{d(d+1)},\\
 \overline p_{\rm unused}&=\frac{\tr[Y^\dagger(P_0-W_0W_0^\dagger)Y]}{d}.
\end{aligned}
\label{eq:means}
\end{equation}
\topic{Worst input}
Let $\mathcal W(K)$ be the numerical range of $K$, the set of all $\langle\psi|K|\psi\rangle$ for unit vectors $\ket{\psi}$. The least possible overlap is the distance of this set from zero, so
\[
 1-F_{\min}=1-\min_{z\in\mathcal W(K)}|z|^2 .
\]
For each angle $\theta$ the least eigenvalue $m$ of $(e^{-\ii\theta}K+e^{\ii\theta}K^\dagger)/2$ bounds the rotated real part from below. Thus $1-\max(0,m)^2$ is an upper bound. The minimizing eigenvector supplies a reachable point. By convexity of the numerical range, segments between such points give lower bounds by taking the closest point to zero. We vary $\theta$ by bisection. In Fig.~\ref{fig:chains} the two bounds agree to $10^{-12}$ in double precision at each fixed field and time.

\topic{Twelve qubits}
We drew 36 independent field coefficients uniformly from $[-0.5,0.5]$, one for each local Pauli operator, and diagonalized the full Hamiltonian of dimension 4096. At $\lambda=800$, $t=1$, the mean and worst errors are $1.09\times10^{-5}$ and $4.59\times10^{-5}$. At $t=10$ the worst error reaches $3.15\times10^{-3}$. Over the 24 sampled points, the mean population in unused zero-energy states satisfies $\overline p_{\rm unused}<9\times10^{-11}$. With only $X,Z,X$ fields on blocks 1 to 3, rescaling one draw to $[-a,a]$ for $a=0,0.1,0.5,1$ gives mean errors $(5.73,5.79,7.27,13.15)\times10^{-6}$ at $\lambda=800$, $t=1$.

\topic{Restricted fields}
All restricted fields act on all four sites in each named block. For 16 qubits we use $Z$ on block 1 and $X$ on block 2, with $a=0.5$. Only $S_X^1 S_Z^2$ can change sign among the five symmetries. Fixing the other four leaves an exact 4096-dimensional sector with 64 unused zero-energy states. Here $S_X^b$ and $S_Z^b$ are products of all four $X$ or all four $Z$ operators in block $b$. Thus the 16-qubit slope in Fig.~\ref{fig:chains}(a) applies to the restricted field.

\clearpage
\section{Pulse phases and calibration}\label{sec:control}
The two forward pulses can produce a coherent error even when $V=0$. We first identify the logical phase responsible for this effect and then determine how accurately each control must be set to retain the inverse-square bound.

\topic{Logical phase of the pulse pair}
The target contains two contributions,
\[
 \Ht=W_0^\dagger D W_0+H_{\rm v},\quad
 H_{\rm v}=-W_0^\dagger GRGW_0 .
\]
The second term includes the extra field that $D$ cancels. With $D$ off, the projected pulse in the End Matter contains the logical rotation $-{\ii}K_{\rm v}$, $K_{\rm v}=\tau H_{\rm v}/4$. In an interaction picture relative to $U=e^{-\ii\Ht t}$, expanding the two endpoint factors to first order in $K_{\rm v}$ gives
\begin{equation}
\begin{aligned}
 &U^\dagger (I-\ii K_{\rm v})U(I-\ii K_{\rm v})
  = I-\ii X_++O(\tau^2),\\
 &\hspace{4em} X_\pm=K_{\rm v}\pm U^\dagger K_{\rm v}U .
\end{aligned}
\label{eq:phase}
\end{equation}
Two forward pulses give $X_+$. Using the same prepared isometry at input and output takes the adjoint at the output and gives $X_-$. These terms can differ strongly even at zero field.

\topic{Infidelity from a phase error}
For a small Hermitian $X$, the first two corrections to the overlap are $-\ii\langle X\rangle$ and $-\langle X^2\rangle/2$. Taking the squared modulus gives
\[
 1-|\langle e^{-\ii X}\rangle|^2
 =\langle X^2\rangle-\langle X\rangle^2+O(\norm X^3).
\]
The Haar moments used in Sec.~\ref{sec:chains} give the mean variance $[\tr X^2-(\tr X)^2/d]/(d+1)$. On two blocks with $J_2=1$, $H_{\rm v}=\bar Z_2\bar Z_3-\bar Z_3$ is traceless with $\tr H_{\rm v}^2=2d$. At short target times, $X_+\to\tau H_{\rm v}/2$, whereas $X_-\to0$. For $d=16$ and $\omega=0.6$, this rotation alone gives
\begin{equation}
\lambda^2\,\overline{\mathrm{Var}(X_+)}
 \ \longrightarrow\ \frac{2d}{d+1}\left(\frac{\pi}{2\omega}\right)^2\simeq 12.901.
\label{eq:variance}
\end{equation}
\topic{Removing the extra rotation}
At $\lambda=3200$ the zero-field mean infidelity of the original pair is 0.989 times the field-on mean. Because endpoint and bulk errors interfere, this ratio cannot be read as a fraction of error caused by the pulses. Restoring $D/4$ gives the phase generator $\tau\Ht/4$ at each end. The main interval is then shortened by $\tau/2$. The target rotations commute and their times add to
\[
 \tau/4+(t-\tau/2)+\tau/4=t .
\]
For the alternating chain, both pairs have $O(\lambda^{-2})$ infidelity. The correction reduces the coefficient. At $\lambda=3200$ the eight-qubit mean with the field on falls from $1.04\times10^{-6}$ to $2.75\times10^{-8}$ (Table III of the Letter).

\topic{Four independent controls}
Table~\ref{tab:controls} gives sufficient tolerances at fixed size and time. We vary one control at a time with the other settings fixed. The first two rows concern the pulses, and the last two concern the main coupling and the relative strengths of paired penalties.

\newpage
\topic{Pulse height and duration}
A fractional pulse gain error $\xi$ multiplies the first-order virtual amplitude by $1+\xi$. For an odd harmonic $k=e/\omega$, a fractional duration error $\eta$ changes the phase at the end of the pulse to
\[
 e^{-\ii\lambda e\tau(1+\eta)}=-e^{-\ii\pi k\eta}.
\]
Substitution in Eq.~(11) of the Letter gives the relative change in the virtual amplitude,
\begin{equation}
\begin{aligned}
 &(1+\xi)(1+e^{-\ii\pi k\eta})/2-1\\
 &\qquad=\xi-\ii\pi k\eta/2+O(k^2\eta^2+|k\xi\eta|).
\end{aligned}
\label{eq:calibration}
\end{equation}
The amplitude being corrected is $O(\lambda^{-1/2})$. To keep the residual at $O(\lambda^{-1})$, it suffices to make both $|\xi|$ and $|\eta|$ of order $\lambda^{-1/2}$. Multiplying by the pulse strength $\sqrt{\lambda}/2$ or duration $\pi/(\lambda\omega)$ gives the absolute tolerances in Table~\ref{tab:controls}.

The two controls have different prefactors. Equation~\eqref{eq:calibration} shows that timing is more sensitive by $\pi |k|/2$, between 14.1 and 17.3 on the A to B bond. At $\lambda=3200$ and $V=0$, mean errors for ideal controls, $\xi=1/\sqrt\lambda$ alone, and $\eta=1/\sqrt\lambda$ alone are $1.68\times10^{-8}$, $4.08\times10^{-8}$, and $8.96\times10^{-6}$, respectively. Both pulses share the same imperfection, and the main duration is held fixed.

\begin{table}[t]
\caption{\label{tab:controls}Sufficient control precision for $O(\lambda^{-2})$ infidelity at fixed size and time. Each control is varied separately. Absolute errors are in energy units except for duration, which is in time units.}
\begin{ruledtabular}
\begin{tabular}{lll}
Control & Relative error & Absolute error\\ \hline
Pulse coupling & $O(\lambda^{-1/2})$ & $O(1)$\\
Pulse duration & $O(\lambda^{-1/2})$ & $O(\lambda^{-3/2}/\omega)$\\
Main coupling & $O(\lambda^{-1})$ & $O(\lambda^{-1/2})$\\
Paired penalties & $O(\lambda^{-2})$ & $O(\lambda^{-1})$
\end{tabular}
\end{ruledtabular}
\end{table}
\topic{Coupling during the main interval}
Each virtual path contains two factors of $G$. A fractional gain error $\zeta$ in $\sqrt{\lambda}G$ therefore changes the virtual interaction by
\[
 [(1+\zeta)^2-1]H_{\rm v}=(2\zeta+\zeta^2)H_{\rm v}.
\]
At fixed $D$, taking $\zeta=O(\lambda^{-1})$ keeps the resulting logical error at order $1/\lambda$ over a fixed time.

\topic{Mismatch within a block}
The two $ZZ$ penalties in a block cancel on the code. A fractional change $\Delta$ in the first one adds the logical field $\lambda z_b\Delta\bar Z_{2b-1}$. Its strength is $O(1/\lambda)$ if $\Delta=O(\lambda^{-2})$. This gives the last row of Table~\ref{tab:controls}.

\topic{Fixed mismatch}
With fixed $\Delta\ne0$, the perturbative term decreases with $\lambda$ while the logical field grows. For positive constants $a_0,b_0$, the estimate $a_0/\lambda+b_0\lambda|\Delta|$ is minimized at $\lambda=\sqrt{a_0/(b_0|\Delta|)}$. At $\Delta=0.001$ on block B, $t=1$ and $V=0$, the mean infidelities at $\lambda=20,50,100,400$ are $0.00964,0.0289,0.0927,0.814$.

\clearpage
\section{Geometry and noise limits}\label{sec:limits}
Closing the chain can produce a frequency shared by the coupling and a local error. A branch can couple the code to other states of zero penalty energy even when frequencies remain separated. We analyze these two failures and specify the noise and sampling assumptions of the numerical tests.

\topic{Closing the chain}
For an even number of blocks, add the bond from $n$ to 1 and its compensating field. The conserved operators become $S_X^b S_Z^{b+1}$ with cyclic indices. Adjacent bonds still have disjoint frequencies and disjoint bonds still cancel in pairs of opposite order. The open-chain proof applies. The full four-block ring test gives a maximum residual of $5.6\times10^{-16}$. Closing an odd alternating chain starting with A adds an A to A link with changes $4\omega,6\omega$. Both occur for single-site errors and both violate the odd-harmonic condition. This pattern loses the guarantee on an odd ring.

\topic{A branching counterexample}
Consider two outgoing bonds from one block to distinct neighbors $c,d$ with the same $z$. Let the source have coefficient $x$ and first $XX$ sign $r$. Let the two neighbors have opposite first $ZZ$ signs $s,-s$. For unit bond magnitudes write the two couplings as
\begin{equation}
\begin{aligned}
 G_j&=a(Z_2+\eta_j Z_4)X_3^{(j)},\qquad j=c,d,\\
 a^2&=(z^2-x^2)/z,\qquad \eta_j=\operatorname{sgn}J_j .
\end{aligned}
\label{eq:branch}
\end{equation}
Here $Z_2$ and $Z_4$ act on the source block. Applying $Z_2$ twice restores the source, but each neighbor has its second $ZZ$ sign flipped. Their energy changes cancel. This final state is outside the code at zero penalty energy. The two time orderings lead to opposite neighbor contributions $\pm 2sz$ but the same source contribution $-2rx$. The sum of their inverse energy denominators is
\begin{equation}
\frac{1}{2(sz-rx)}+\frac{1}{2(-sz-rx)}=\frac{rx}{z^2-x^2}.
\label{eq:paths}
\end{equation}
Using $Z_4$ twice reverses $r$ in both denominators and multiplies the product by $\eta_c\eta_d$. The mixed choices use different source pairs and cancel between opposite orders. The relative factor between the two remaining contributions is $-\eta_c\eta_d$.

Multiplying the sum in Eq.~\eqref{eq:paths} by $-a^2(1-\eta_c\eta_d)$ gives the coefficient of $X_3^{(c)}X_3^{(d)}$ in $-P_0GRG$ on this input,
\begin{equation}
-\frac{rx}{z}(1-\eta_c\eta_d).
\label{eq:leakage}
\end{equation}
For A feeding two B blocks, $x=0.3$ and $z=3$. The $Z_2$ paths alone give magnitude $0.1$. By Eq.~\eqref{eq:leakage}, the full matrix element vanishes for equal signs and has magnitude $0.2$ for opposite signs, as verified in the four-block test. This order-one leakage violates target matching even with spectral separation. A two-color assignment alone therefore gives no guarantee for general signed networks.

\topic{Errors that escape protection}
A term proportional to $X_1X_2$ already acts as $\bar X_{2b}$, so its effect persists as $\lambda$ grows. For a varying field $v(u)E$, first-order leakage at a signed change $f$ of $E$ depends on the integral
\[
 \int_0^t v(u)e^{\ii\lambda f u}\,du .
\]
For a constant field and $f\ne0$ the integral is bounded by $2|v|/(\lambda|f|)$. A Fourier component near $-\lambda f$ can instead cancel the fast phase. A mixed process can likewise be driven at the negative sum $-\lambda(f_G+f_E)$. For the alternating chain the smallest nonzero magnitude in these two sets is $\lambda\omega$. A bound for stochastic time-dependent noise would need assumptions on this spectral weight.

\topic{Numerical checks}
The eight-qubit runs use seed 20261215. We average the ten times within each field and resample the 16 fields 5000 times (seed 7301), keeping the same indices across protocols and penalties. The intervals use percentiles 2.5 and 97.5. Each slope fits $\log(1-\overline F)$ against $\log\lambda$ on the stated grid, repeated within each resample. The intervals reflect field sampling only. Fast factors $e^{-\ii\lambda et}$ sampled every 0.1 time units can produce nonmonotone scaled errors. At $\lambda=3200$ the uniform and alternating bare means are $1.374\times10^{-4}$ and $9.867\times10^{-5}$.

\topic{Reference protocols}
For the ideal SW comparison we use $e^{\ep S}W_0$ at both endpoints, with $S$ defined by Eq.~\eqref{eq:local} for each spectrum. At $\lambda=6400$ the corrected pair gives $6.58\times10^{-9}$ against $6.75\times10^{-5}$ for the uniform bare reference and $6.92\times10^{-9}$ for alternating SW. The longer chains use seed 12172026.

\topic{Local error bound}
As an independent check of Sec.~\ref{sec:size} on two blocks, between $\lambda=200$ and 12800 the norm in Eq.~\eqref{eq:remainder} multiplied by $\lambda$ changes from 5.47 to 5.46, and $\lambda\norm{\Up(V)-e^{\ep S}U_*}$ changes from 6.8297 to 6.8325. The scripts for regenerating the data and figures are available at \url{https://github.com/lifeisphy/one-pulse-ising}.

%% file: mechanism.tex
\begin{tikzpicture}[x=1mm,y=1mm,>=Stealth,
    font=\sffamily\fontsize{8}{9}\selectfont,text=ink,
    energyline/.style={line width=1.05pt,line cap=round},
    patharrow/.style={-{Stealth[length=1.75mm,width=1.36mm]},line width=.72pt},
    panel/.style={draw=framegray,line width=.4pt},
    title/.style={font=\sffamily\bfseries\fontsize{8.1}{9}\selectfont},
    smalltext/.style={font=\sffamily\fontsize{7.55}{8.5}\selectfont},
    lab/.style={font=\fontsize{8.55}{9.5}\selectfont,inner sep=.4pt}]
\foreach \shiftx in {0,43.5}{
  \begin{scope}[shift={(\shiftx,0)}]
    \draw[panel] (0,0) rectangle (41.5,33);
    \draw[framegray,densely dashed,thin] (3,12.5)--(38.5,12.5);
    \draw[energyline,ink] (3,12.5)--(10.5,12.5);
    \draw[energyline,ink] (17,23.4)--(24.5,23.4);
    \draw[patharrow,ink] (6.8,13.1)--(19,22.8);
    \node[lab] at (9,20.1) {$\sqrt{\lambda}\,G$};
    \node[lab] at (20.75,25.9) {$\lambda e$};
    \node[lab] at (6.75,10.25) {$0$};
  \end{scope}
}
\node[title] at (20.75,29.9) {(a) Second-order coupling};
\draw[energyline,tealx] (31,12.5)--(38.5,12.5);
\draw[patharrow,tealx] (22.5,22.8)--(34.7,13.1);
\node[lab,tealx] at (32.5,20.1) {$\sqrt{\lambda}\,G$};
\node[lab,tealx] at (34.75,10.25) {$0$};
\fill[tealx!8] (.1,.1) rectangle (41.4,8);
\node[lab,tealx] at (20.75,4) {$-P_0 G R G P_0=O(1)$};
\begin{scope}[shift={(43.5,0)}]
  \node[title] at (20.75,29.9) {(b) Frequency separation};
  \draw[patharrow,rust] (22.5,22.8)--(34.7,18.3);
  \draw[rust,dashed,line width=.55pt] (22.5,22.8)--(27.75,12.5);
  \draw[energyline,rust] (31,17.7)--(38.5,17.7);
  \node[lab,rust] at (32.4,23.3) {$V$};
  \node[lab,rust] at (34.5,15.1) {$\lambda f\ne 0$};
  \draw[rust,line width=1pt] (26.65,11.4)--(28.85,13.6) (26.65,13.6)--(28.85,11.4);
  \node[lab] at (27.75,10) {$0$};
  \fill[rust!7] (.1,.1) rectangle (41.4,8);
  \node[lab,rust] at (20.75,4) {$-\lambda^{-1/2} P_0 V R G P_0=0$};
\end{scope}
\begin{scope}[shift={(0,-25)}]
  \draw[panel] (0,0) rectangle (85,23.2);
  \node[title,anchor=west] at (.6,20) {(c) One pulse prepares the first-order correction};
  \fill[tealx!8] (12,6.4) rectangle (30.5,16.5);
  \fill[ink!5] (30.5,6.4) rectangle (64,16.5);
  \fill[tealx!8] (64,6.4) rectangle (82.5,16.5);
  \draw[->,thin,ink] (12,6.4)--(83.4,6.4);
  \draw[thin,framegray] (12,6.4)--(12,16.5);
  \draw[tealx,line width=1.25pt] (12,11.45)--(30.5,11.45) (64,11.45)--(82.5,11.45);
  \draw[ink,line width=1.25pt] (30.5,11.45)--(30.5,16.5)--(64,16.5)--(64,11.45);
  \node[anchor=east,lab] at (10.6,16.5) {$\sqrt{\lambda}$};
  \node[anchor=east,lab] at (10.6,11.45) {$\sqrt{\lambda}/2$};
  \node[anchor=east,lab] at (10.6,6.4) {$0$};
  \node[smalltext,tealx] at (21.25,14.1) {Prepare};
  \node[smalltext] at (47.25,13.55) {Simulate};
  \node[smalltext,tealx] at (73.25,14.1) {Read out};
  \node[lab,tealx] at (21.25,8.8) {$D/4$};
  \node[lab] at (47.25,8.8) {$D$};
  \node[lab,tealx] at (73.25,8.8) {$D/4$};
  \node[lab] at (21.25,3.2) {$\tau$};
  \node[lab] at (47.25,3.2) {$t-\tau/2$};
  \node[lab] at (73.25,3.2) {$\tau$};
\end{scope}
\fill[ink] (0,-34.8) rectangle (85,-26.8);
\node[white,font=\sffamily\bfseries\fontsize{8.6}{10}\selectfont] at (42.5,-30.8)
  {Infidelity bound\qquad $O(\lambda^{-1})\ \longrightarrow\ O(\lambda^{-2})$};
\end{tikzpicture}